\documentclass[aps,prd,reprint,amsmath,amssymb]{revtex4-2}
\usepackage{bm}
\usepackage{upgreek}
\usepackage{mathrsfs}
\usepackage{esint}
\usepackage{tikz}
\usetikzlibrary{arrows.meta}
\usepackage[hidelinks]{hyperref}
\hypersetup{
  pdftitle={Seiberg-Witten geometry of linear quiver gauge theories with antisymmetric matter},
  pdfauthor={Xinyi Cai, Jiahao Chen, Xinyu Zhang},
  pdfkeywords={Supersymmetric Gauge Theory, Extended Supersymmetry, Nonperturbative Effects}
}

\definecolor{brane blue}{RGB}{0,86,207}
\tikzset{
    nsfive/.style={draw=black,line width=.55pt},
    dfour/.style={draw=brane blue,line width=.55pt},
    orientifold/.style={text=red,fill=white,inner sep=0pt},
    flavor/.style={circle,fill=black,inner sep=1pt},
    gauge node/.style={circle,draw,minimum size=7.5mm,inner sep=0pt},
    mirror node/.style={circle,draw,dashed,minimum size=8.5mm,inner sep=0pt},
    tensor node/.style={rectangle,draw,minimum height=6mm,minimum width=12mm,inner sep=1.5pt},
    row label/.style={inner sep=1pt,anchor=east},
    edge label/.style={midway,above=2pt,inner sep=1pt,fill=white},
    qgauge/.style={
        draw,
        circle,
        minimum size=5mm,
        inner sep=0pt
    },
    qmatter/.style={
        draw,
        rectangle,
        minimum size=5mm,
        inner sep=0pt
    }
}

\newcommand{\braneaxes}{%
  \draw[-{Latex[length=1.6mm]}] (0,-.35)--(0,.35) node[above] {$v$};
  \draw[-{Latex[length=1.6mm]}] (0,-.35)--(.7,-.35) node[right] {$x^6$};
}
\newcommand{\compactaxes}{%
  \draw[-{Latex[length=1.6mm]}] (0,-.35)--(0,.45) node[above] {$v$};
  \draw[-{Latex[length=1.4mm]}] (0,-.35) arc (180:270:.42 and .16);
  \draw (.42,-.51) arc (270:360:.42 and .16) node[right] {$x^6$};
  \draw[dashed] (0,-.35) arc (180:0:.42 and .16);
}

\def\Dfourlevels{-.095,0,.095}
\newcommand{\Dfourarc}[3]{%
  \foreach \z in \Dfourlevels
    \draw[dfour] ({4.55+2.85*cos(#1)},{1.26*sin(#1)+(#3)+\z})
      arc[start angle=#1,end angle=#2,x radius=2.85,y radius=1.26];
}
\newcommand{\NSfiveat}[3][.42]{%
  \draw[nsfive] ({4.55+2.85*cos(#2)},{1.26*sin(#2)+(#3)-#1})
    -- ++(0,{2*#1});
}

\newcommand{\interiorquiver}[2]{%
  \begin{tikzpicture}[baseline=(current bounding box.center)]
    \foreach \i in {1,...,#1}
      \node[qgauge] (n\i) at (0.9*\i,0) {};
    \foreach \i [evaluate=\i as \j using int(\i-1)] in {2,...,#1}
      \draw (n\j)--(n\i);
    \node[qmatter] (A) at (0.9*#2,0.9) {$\mathrm A$};
    \draw (n#2)--(A);
    \path (0.9,-0.45) (0.9,1.35);
  \end{tikzpicture}%
}

\begin{document}

\title{Seiberg-Witten geometry of linear quiver gauge theories with antisymmetric matter}
\author{Xinyi Cai}
\author{Jiahao Chen}
\author{Xinyu Zhang}
\email{xinyu.zhang@zju.edu.cn}
\affiliation{Zhejiang Institute of Modern Physics, School of Physics, Zhejiang University,
866 Yuhangtang Rd, Hangzhou, Zhejiang 310058, China}
\date{\today}

\begin{abstract}
We study the Seiberg-Witten geometry of four-dimensional $\mathcal{N}=2$ linear $\mathrm{SU}$
quiver gauge theories with antisymmetric hypermultiplets at one or both terminal vertices. Starting
from the supersymmetric partition function in the $\Omega$-background, we derive the limit-shape
equations and identify the analytic continuations of the amplitude functions across
their cuts with instanton Weyl (iWeyl) reflections. Each antisymmetric hypermultiplet
supplies a reflected amplitude at a terminal vertex. With one such hypermultiplet the
continuation rules extend to a finite linear quiver, and with two they extend to the
cover of a necklace quiver with a mass twist. We construct the Seiberg-Witten curves from the
invariant characters and show how the quiver reflections act on the spectral coordinates.
Our results agree with earlier string-theoretic Seiberg-Witten solutions
and provide a field-theoretic realization of the orientifold reflections.
\end{abstract}

\maketitle

\section{Introduction and Summary}

In four-dimensional $\mathcal N=2$ supersymmetric gauge theories, the Seiberg-Witten (SW) geometry encodes the
nonperturbative low-energy dynamics on the Coulomb branch \cite{Seiberg:1994rs,Seiberg:1994aj}. It
consists of a family of curves $\varSigma_u$ equipped with a meromorphic differential $\lambda$ whose
periods give the electric and magnetic special coordinates.

For theories with a type IIA realization in terms of D4-, NS5-, and D6-branes, the SW curve emerges
upon lifting the brane configuration to M-theory
\cite{Witten:1997sc,Landsteiner:1997ei,Landsteiner:1998pb,Park:1998zh,Uranga:1998uj,Argyres:2002xc}.
When orientifold planes are present, their reflections constrain the brane configuration on the cover
and hence the form of the curve. We ask how these reflections arise
in the microscopic four-dimensional gauge theory.

Instanton counting provides a purely field-theoretic route to the SW
geometry \cite{Nekrasov:2002qd,Nekrasov:2003rj}. In the $\Omega$-background,
supersymmetric localization reduces the partition function to a sum over instanton
configurations. In the flat-space limit, the logarithm of the partition function determines
the SW prepotential, while the dominant configuration obeys the limit-shape equations
that encode the SW curve.

The first applications of this method involved theories with classical
simple gauge groups \cite{Nekrasov:2003rj,Marino:2004cn,Nekrasov:2004vw,Shadchin:2004yx,Shadchin:2005cc}.
Subsequently, Nekrasov and Pestun developed a systematic solution for mass-deformed
superconformal $\mathrm{SU}$ quiver gauge theories with fundamental and bifundamental
hypermultiplets \cite{Nekrasov:2012xe}. They interpreted the limit-shape
equations as rules for analytic continuation that generate an instanton Weyl
(iWeyl) group, whose invariant characters encode the global SW geometry
in terms of local saddle-point data. This construction was later extended to quivers with alternating $\mathrm{SO}$ and
$\mathrm{USp}$ gauge groups \cite{Zhang:2019msw}.

We apply this approach to mass-deformed superconformal linear $\mathrm{SU}$
quivers with antisymmetric hypermultiplets at one or both terminal vertices
and to their asymptotically free decoupling limits. The key observation is
that the reflected amplitude contributed by each antisymmetric hypermultiplet
plays the role of a missing neighbor in the limit-shape equations.
One reflection extends the quiver to a finite chain, while two generate
the cover of a necklace quiver with a mass twist. In either case the
reflection constraints allow us to use the known iWeyl characters of the
auxiliary quiver without introducing new Coulomb parameters. We obtain
a polynomial SW curve in the first case and a bilateral Laurent series
in the second. On the necklace cover, composing the two orientifold reflections
translates the base by the mass twist and rescales the spectral coordinate.
At weak coupling we identify the physical cycles and use the electric
periods to determine the polynomial parts of the characters once their
pole and asymptotic data are fixed.

For a single gauge group with one antisymmetric hypermultiplet, we show
that the principal part prescribed by the local orientifold geometry
\cite{Landsteiner:1998pb} is compatible with the moment constraints
order by order. Tuning two masses and decoupling the remaining flavors
also recovers Shadchin's cubic \cite{Shadchin:2005cc}. With two antisymmetric hypermultiplets, we match
the leading weak-coupling coefficients of the effective quartic in the
asymptotically free theories \cite{Ennes:1999rn} and recover the theta-function
weights of the elliptic model at tuned masses in the conformal theory
\cite{Ennes:Elliptic}.

The rest of this paper is organized as follows. We describe the theories and their
brane realizations in Sec.~\ref{sec:quiver} and derive the limit-shape equations
and iWeyl reflections in Sec.~\ref{sec:Omega}. We construct the SW geometry for one
antisymmetric hypermultiplet in Sec.~\ref{sec:SW1} and for two in Sec.~\ref{sec:SW2},
comparing each single-vertex case with earlier results. The Appendix classifies
conformal linear quivers with antisymmetric matter at an interior vertex.

\section{Supersymmetric quiver gauge theories}
\label{sec:quiver}

The type IIA brane construction relates the matter content of a quiver
to the geometry of its SW curve. We first recall this relation for linear
and necklace quivers, then examine how orientifold planes implement
antisymmetric matter.

\subsection{Standard quiver gauge theories}

Consider a four-dimensional $\mathcal N=2$ supersymmetric gauge theory specified by a quiver $\gamma$. 
Each vertex $i\in \mathrm{Vert}_\gamma$ carries an $\mathrm{SU}(n_i)$ gauge factor and $w_i$ fundamental
hypermultiplets of masses $m_{i,f}$ ($f=1,\ldots,w_i$). The total gauge group is
\begin{equation}
G =  \prod_{i\in \mathrm{Vert}_\gamma} \mathrm{SU}(n_i).
\end{equation}
An oriented edge $e$ from $s_e$ to $t_e$ carries a bifundamental
hypermultiplet of mass $m_e$. Its two chiral multiplets $Q_e$ and
$\tilde Q_e$ transform in $(\overline{\mathbf n}_{s_e},\mathbf n_{t_e})$
and $(\mathbf n_{s_e},\overline{\mathbf n}_{t_e})$, respectively.

In $\mathcal N=1$ superspace, the vector multiplet at vertex $i$ consists of a vector
superfield $V_i$ with field strength $W_{i\beta}$ and an adjoint chiral superfield $\varPhi_i$.
We write $Q_{i,f}$ and $\tilde Q_{i,f}$ for the chiral multiplets of the $f$th fundamental
hypermultiplet. The Lagrangian is
\begin{equation}
\begin{aligned}
\mathcal L={}&\sum_i\left(\frac{\tau_i}{8\uppi\mathrm{i}}
 \int \mathrm{d}^2\theta\,\operatorname{tr}(W_{i\beta}W_i^\beta)+\mathrm{H.c.}\right)\\
 &+\sum_i\frac{\operatorname{Im} \tau_i}{4\uppi}\int \mathrm{d}^4\theta\,
 \operatorname{tr}(\varPhi_i^\dagger \mathrm{e}^{V_i}\varPhi_i \mathrm{e}^{-V_i})\\
 &+\sum_{i,f}\int \mathrm{d}^4\theta\,\operatorname{tr}\big(
 Q_{i,f}^\dagger \mathrm{e}^{V_i}Q_{i,f}
 +\tilde Q_{i,f}\mathrm{e}^{-V_i}\tilde Q_{i,f}^\dagger\big)\\
 &+\sum_e\int \mathrm{d}^4\theta\,\operatorname{tr}(Q_e^\dagger \mathrm{e}^{V_{t_e}}Q_e \mathrm{e}^{-V_{s_e}})\\
 &+\sum_e\int \mathrm{d}^4\theta\,\operatorname{tr}(\tilde Q_e^\dagger \mathrm{e}^{V_{s_e}}\tilde Q_e \mathrm{e}^{-V_{t_e}})\\
 &+\int \mathrm{d}^2\theta\,\mathcal W+\int \mathrm{d}^2\bar\theta\,\bar{\mathcal W}.
\end{aligned}
\end{equation}
Here $\tau_i$ is the complexified gauge coupling
\begin{equation}
\tau_{i}=\frac{\vartheta_{i}}{2\uppi}+\frac{4\uppi\mathrm{i}}{g_{i}^{2}},
\end{equation}
where $g_{i}$ and $\vartheta_{i}$ are the Yang-Mills coupling and the theta angle, respectively. The superpotential is given by
\begin{equation}
\begin{aligned}
\mathcal W={}&\sum_{i,f}\tilde Q_{i,f}(\varPhi_i+m_{i,f})Q_{i,f}\\
 &+\sum_e\operatorname{tr}\big(\tilde Q_e(\varPhi_{t_e}Q_e-Q_e\varPhi_{s_e}+m_eQ_e)\big).
\end{aligned}
\end{equation}

The Coulomb branch of vacua is parametrized at weak coupling by the vacuum expectation values of the adjoint scalars $\varphi_i$ in the chiral superfields $\varPhi_i$,
\begin{equation}
  \langle \varphi_i \rangle
    =\operatorname{diag}\left(a_{i,1},\ldots,a_{i,n_i}\right),
    \quad
    \sum_{\alpha=1}^{n_i}a_{i,\alpha}=0.
\end{equation}

For the theories considered here, we may focus without loss of generality on
mass-deformed superconformal quivers. The vanishing of the one-loop beta function
at every vertex imposes the balance condition
\begin{equation}
2n_{i}-\sum_{e: t_e=i} n_{s_e}-\sum_{e: s_e=i}n_{t_e} = w_{i}.
\end{equation}
Asymptotically free theories follow by decoupling a subset of fundamental hypermultiplets in an
appropriate scaling limit.

\subsubsection{Linear quiver gauge theories}

The linear quiver gauge theory with gauge group $\prod_{i=1}^r \mathrm{SU}(n_i)$ is associated with the $A_r$ Dynkin diagram. We orient each edge from vertex $i$ to vertex $i+1$ and denote its bifundamental mass by $m_i$.

\begin{figure}[tbp]
    \centering
\begin{tikzpicture}
  \begin{scope}[yshift=1.1cm]
    \braneaxes
  \end{scope}
  \foreach \x in {1.4,2.7,4,6.1,7.4}
    \draw[nsfive] (\x,0)--(\x,2.2);
  \foreach \y in {0.8,1.1,1.4}
    \draw[dfour] (1.4,\y)--(2.7,\y) (4,\y)--(4.6,\y) (5.5,\y)--(6.1,\y);
  \foreach \y in {0.95,1.25}
    \draw[dfour] (2.7,\y)--(4,\y) (6.1,\y)--(7.4,\y);
  \node at (5.05,1.1) {$\cdots$};
  \foreach \x/\y in {2.35/0.5,3/1.65,3.8/0.45,7.1/0.65}
    \node[flavor] at (\x,\y) {};
\end{tikzpicture}
    \caption{Type IIA realization of a linear quiver with gauge group $\prod_{i=1}^r\mathrm{SU}(n_i)$.
Black vertical lines, blue horizontal segments, and black dots denote NS5-, D4-, and D6-branes,
respectively.}
\label{fig:IIA-general-linear-quiver}
\end{figure}
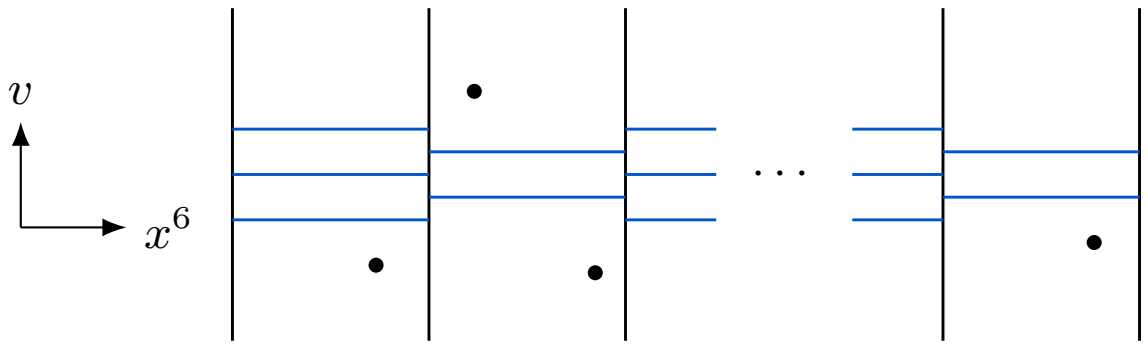

In the type IIA realization \cite{Witten:1997sc}, as shown in Fig.~\ref{fig:IIA-general-linear-quiver}, we introduce $r+1$ parallel NS5-branes labeled $0,\ldots, r$, extended along $x^{0,1,2,3,4,5}$, separated along $x^6$, and localized at $x^7=x^8=x^9=0$. In the $i$th interval between $\mathrm{NS5}_{i-1}$ and $\mathrm{NS5}_i$, a stack
of $n_i$ parallel D4-branes stretches along $x^{0,1,2,3,6}$ at fixed $x^{4,5}$ and $x^7=x^8=x^9=0$,
accompanied by $w_i$ D6-branes extending along $x^{0,1,2,3,7,8,9}$ at fixed $x^{4,5,6}$.

In the M-theory lift, D6-branes deform the four-manifold $Q$
parametrized by $x^{4,5,6,10}$ from $\mathbb R^3\times\mathbb S^1$
into a multicenter Taub-NUT space.
The NS5- and D4-branes merge into a single smooth M5-brane wrapping
a noncompact holomorphic curve $\varSigma\subset Q$,
\begin{equation}
t^{r+1}+\sum_{i=1}^{r+1}p_i(v)t^{r+1-i}=0,
\end{equation}
which is identified with the SW curve \cite{Witten:1997sc}. Here $v=x^4+\mathrm{i} x^5$, $t$ is a local fiber coordinate, and the polynomials $p_i(v)$ encode the brane data. In the absence of D6-branes, $t=\mathrm{e}^{-(x^6+\mathrm{i} x^{10})}$ in units of the M-theory circle radius.
The SW differential then takes its canonical form $v\,\mathrm{d}\ln t$ \cite{Fayyazuddin:1997by,Henningson:1997hy,Mikhailov:1997jv}.

\subsubsection{Necklace quiver gauge theories}

\begin{figure}[tbp]
    \centering
\begin{tikzpicture}
  \compactaxes
  \foreach \a/\b/\h in {98/120/-.19,120/205/-.115,205/270/-.04,
                         270/334/.04,334/430/.115,430/442/.19}
    {\Dfourarc{\a}{\b}{\h}}
  \node[text=brane blue] at (4.55,1.26) {$\cdots$};
  \foreach \a/\h in {120/-.15,205/-.08,270/0,334/.08,70/.15}
    {\NSfiveat{\a}{\h}}
\end{tikzpicture}
\caption{Type IIA realization of the necklace quiver with gauge group $\prod_{i=1}^r\mathrm{SU}(n)$.
The ellipse represents the $x^6$ circle, with NS5-branes in black and D4-branes in blue.}
\label{fig:IIA-necklace}
\end{figure}
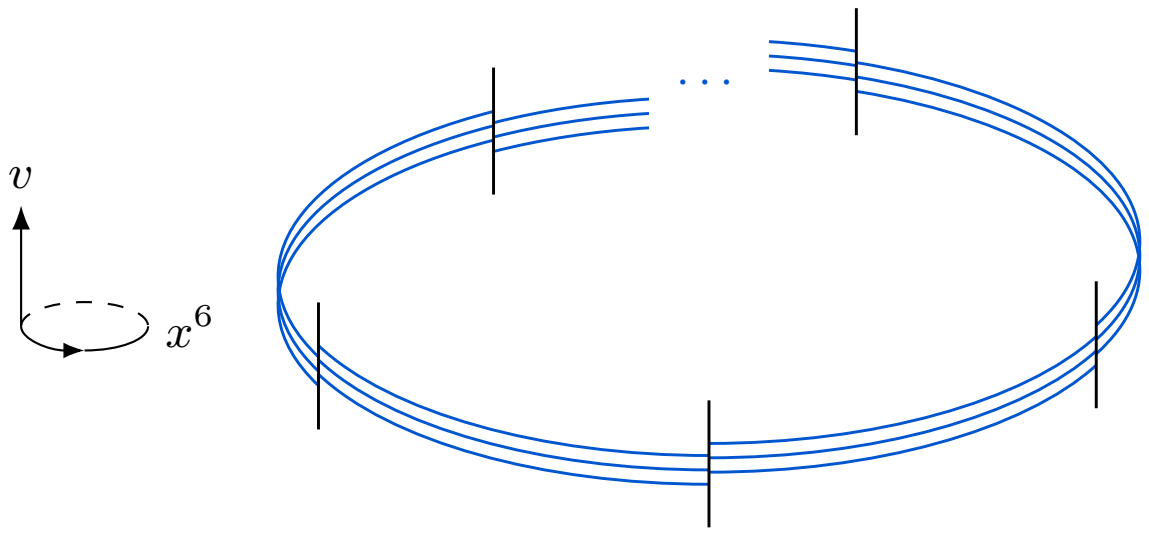

The necklace quiver gauge theory with gauge group $\prod_{i=1}^{r}\mathrm{SU}(n)$ is associated with the affine $\widehat{A}_{r-1}$ Dynkin diagram.
Its type IIA realization consists of $r$ parallel NS5-branes arranged along the compact $x^6$ circle with $n$ D4-branes suspended between each adjacent pair, as shown in Fig.~\ref{fig:IIA-necklace}.

Upon lifting to M-theory, the space parametrized by $x^{4,5,6,10}$ becomes an affine $\mathbb C$-bundle over a genus-one Riemann surface $E$, and the SW curve is an $n$-fold cover of $E$ \cite{Witten:1997sc}. When the total hypermultiplet mass vanishes, the bundle is trivial and the curve in $\mathbb C\times E$ takes the form
\begin{equation}
  v^n+
    \sum_{j=1}^{n}(-1)^j f_j(z)v^{n-j}=0.
\end{equation}
Here $z$ is a coordinate on $E$, and the $f_j$ are meromorphic functions on $E$. For nonzero total mass, the polynomial is defined in local trivializations, with its coefficients transforming under translations of the fiber coordinate $v$ around the cycles of $E$.

\subsection{Linear quivers with antisymmetric matter}

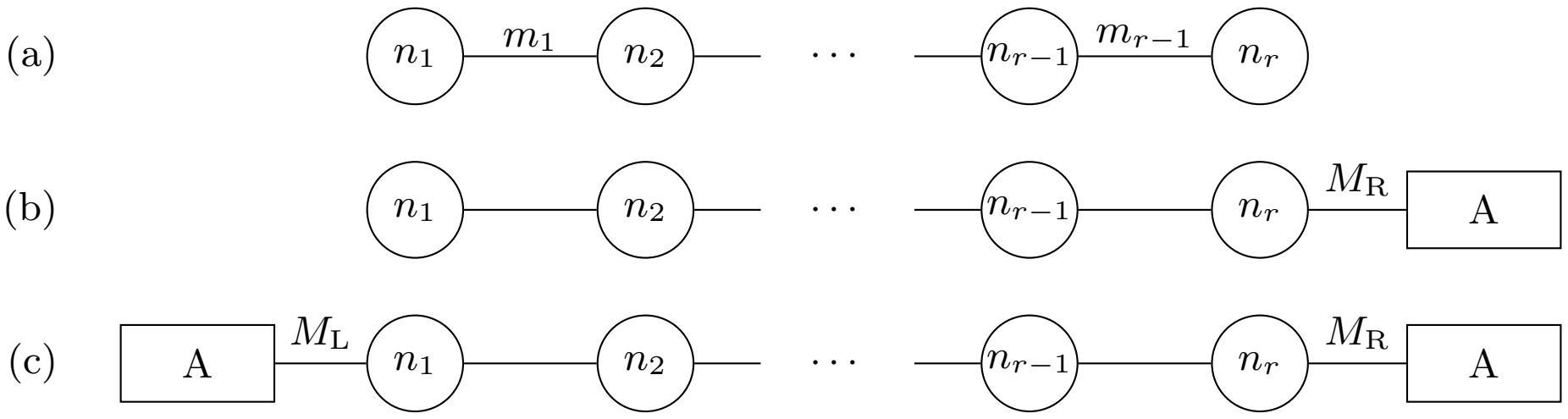
\begin{figure*}
\begin{tikzpicture}
  \node[row label] at (-2.75,2.4) {(a)};
  \node[gauge node] (a1) at (0,2.4) {$n_1$};
  \node[gauge node] (a2) at (1.8,2.4) {$n_2$};
  \node at (3.3,2.4) {$\cdots$};
  \node[gauge node] (ar1) at (4.8,2.4) {$n_{r-1}$};
  \node[gauge node] (ar) at (6.6,2.4) {$n_r$};
  \draw (a1)--node[above,inner sep=1pt] {$m_1$}(a2);
  \draw (a2)--(2.7,2.4);
  \draw (3.9,2.4)--(ar1);
  \draw (ar1)--node[above,inner sep=1pt] {$m_{r-1}$}(ar);

  \node[row label] at (-2.75,1.2) {(b)};
  \node[gauge node] (b1) at (0,1.2) {$n_1$};
  \node[gauge node] (b2) at (1.8,1.2) {$n_2$};
  \node at (3.3,1.2) {$\cdots$};
  \node[gauge node] (br1) at (4.8,1.2) {$n_{r-1}$};
  \node[gauge node] (br) at (6.6,1.2) {$n_r$};
  \node[tensor node] (bas) at (8.35,1.2) {$\mathrm A$};
  \draw (b1)--(b2);
  \draw (b2)--(2.7,1.2);
  \draw (3.9,1.2)--(br1);
  \draw (br1)--(br);
  \draw (br)--node[edge label] {$M_{\mathrm{R}}$}(bas);

  \node[row label] at (-2.75,0) {(c)};
  \node[tensor node] (casl) at (-1.70,0) {$\mathrm A$};
  \node[gauge node] (c1) at (0,0) {$n_1$};
  \node[gauge node] (c2) at (1.8,0) {$n_2$};
  \node at (3.3,0) {$\cdots$};
  \node[gauge node] (cr1) at (4.8,0) {$n_{r-1}$};
  \node[gauge node] (cr) at (6.6,0) {$n_r$};
  \node[tensor node] (casr) at (8.35,0) {$\mathrm A$};
  \draw (casl)--node[edge label] {$M_{\mathrm{L}}$}(c1);
  \draw (c1)--(c2);
  \draw (c2)--(2.7,0);
  \draw (3.9,0)--(cr1);
  \draw (cr1)--(cr);
  \draw (cr)--node[edge label] {$M_{\mathrm{R}}$}(casr);
\end{tikzpicture}
\caption{A circle labeled
$n_i$ denotes $\mathrm{SU}(n_i)$, an edge between circles denotes a bifundamental hypermultiplet of
mass $m_i$, and a box labeled $\mathrm A$ denotes an antisymmetric hypermultiplet. Panel (a) shows
the undecorated quiver. In (b) the right terminal vertex carries an antisymmetric hypermultiplet of
mass $M_{\mathrm{R}}$. In (c) both terminal vertices are decorated, with masses $M_{\mathrm{L}}$ and $M_{\mathrm{R}}$. Fundamental
hypermultiplets are omitted.}
\label{fig:physical-decorations}
\end{figure*}

An antisymmetric hypermultiplet at vertex $i$ contributes as much to the one-loop beta function as $n_i-2$ fundamental hypermultiplets. We take $n_i\ge2$ and count the antisymmetric representation as distinct matter for
$n_i\ge4$, since it is trivial for $\mathrm{SU}(2)$ and equivalent to the
antifundamental for $\mathrm{SU}(3)$.
At an interior vertex this substitution imposes a particularly severe restriction on the allowed sequences $(n_1,\ldots,n_r)$, which we classify in the Appendix. In the main text, we focus on antisymmetric hypermultiplets at the terminal vertices, as shown in Fig.~\ref{fig:physical-decorations}.

We label the left and right terminal vertices by $i_{\mathrm{L}}=1$ and $i_{\mathrm{R}}=r$, respectively. Let $\partial_{\mathrm{AS}}\subseteq\{\mathrm{L},\mathrm{R}\}$
denote the set of terminal labels decorated with an antisymmetric hypermultiplet,
and let $M_A$ be the mass of the hypermultiplet associated with
$A\in\partial_{\mathrm{AS}}$. All sums and products over $A$ run over this set. With $h_i$ the number of antisymmetric
hypermultiplets at vertex $i$ and $n_0=n_{r+1}=0$ on the physical chain, the balance condition becomes
\begin{equation}
  2n_i-n_{i-1}-n_{i+1}=w_i+h_i(n_i-2).
\end{equation}
For $r=1$ both terminal labels refer to the same vertex, which can therefore carry two
antisymmetric hypermultiplets. In this case $h_1=2$, and conformal balance gives $w_1=4$.

\subsubsection{One antisymmetric hypermultiplet}

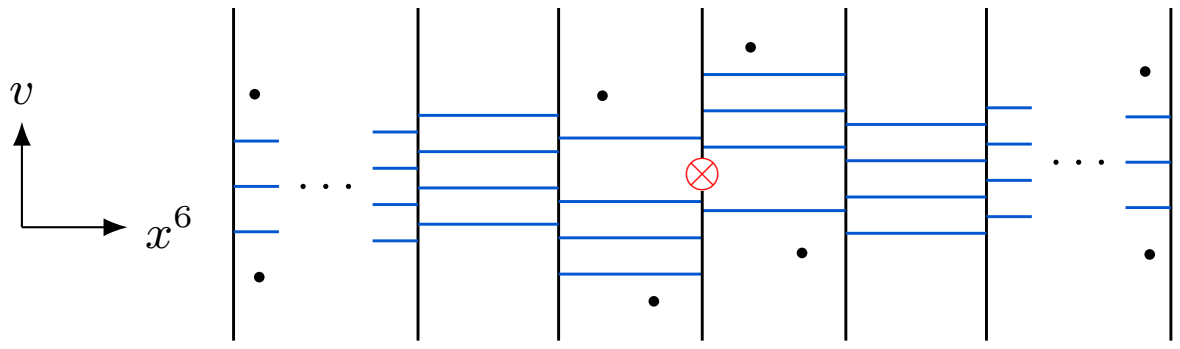
\begin{figure}[tbp]
    \centering
\begin{tikzpicture}
  \begin{scope}[yshift=1.1cm]
    \braneaxes
  \end{scope}
  \begin{scope}[shift={(4.5,1.1)}]
    \foreach \angle in {0,180}{
      \begin{scope}[rotate=\angle]
        \foreach \x in {-.95,-1.88,-3.10}
          \draw[nsfive] (\x,-1.1)--(\x,1.1);
        \foreach \y in {-.66,-.42,-.18,.24}
          \draw[dfour] (-.95,\y)--(0,\y);
        \foreach \y in {-.33,-.09,.15,.39}
          \draw[dfour] (-1.88,\y)--(-.95,\y);
        \foreach \y in {-.44,-.20,.04,.28}
          \draw[dfour] (-2.18,\y)--(-1.88,\y);
        \foreach \y in {-.38,-.08,.22}
          \draw[dfour] (-3.10,\y)--(-2.80,\y);
        \foreach \x in {-2.64,-2.49,-2.34}
          \fill (\x,-.08) circle[radius=.49pt];
        \foreach \x/\y in {-.66/.52,-.32/-.84,-2.96/.53,-2.93/-.68}
          \fill (\x,\y) circle[radius=1pt];
      \end{scope}
    }
    \draw[nsfive] (0,-1.1)--(0,1.1);
    \node[orientifold] at (0,0) {$\otimes$};
  \end{scope}
\end{tikzpicture}
    \caption{
Type IIA realization of the quiver in Fig.~\ref{fig:physical-decorations}(b). The D4-brane stack immediately to the left of the orientifold plane represents the right terminal vertex $\mathrm{SU}(n_r)$. The covering space contains $2r+1$ NS5-branes. The red circled cross marks the $\mathrm{O6}^{-}$-plane. The D4- and D6-branes on the right are the images of those on the left.
    }
    \label{fig:IIA-linear-antisymmetric}
\end{figure}

A linear quiver gauge theory with a single antisymmetric hypermultiplet at a terminal vertex can be realized in type IIA string theory by adding an $\mathrm{O6}^{-}$-plane along $x^{0,1,2,3,7,8,9}$ to the D4/NS5/D6-brane configuration, as shown in Fig.~\ref{fig:IIA-linear-antisymmetric}. 
In the covering space, the $\mathrm{O6}^{-}$-plane intersects the central NS5-brane and reflects the transverse coordinates $x^{4,5,6}$ about its location. Under the orientifold projection, open strings stretching between the stack of D4-branes adjacent to the central NS5-brane and its image are retained in the antisymmetric representation of the gauge group at the terminal vertex.

In the M-theory lift, the $\mathrm{O6}^{-}$-plane is resolved into a smooth geometry in which the
D4/NS5 system again forms a single M5-brane wrapping a holomorphic curve. We place the origin at the
orientifold and choose a local coordinate $t_{\mathrm B}$ in which the involution acts as
$(t_{\mathrm B},v)\mapsto(t_{\mathrm B}^{-1},-v)$. In a reflection-symmetric normalization, the
curve takes the form
\begin{equation}
F(t_{\mathrm B},v)=\sum_{j=0}^{2r+1}B_j(v)t_{\mathrm B}^j=0,
\label{eq:brane-single}
\end{equation}
where $B_j(v)=B_{2r+1-j}(-v)$. The degree in $t_{\mathrm B}$ and the
pairing of coefficients suggest an auxiliary $A_{2r}$ quiver subject to
a reflection constraint.

\subsubsection{Two antisymmetric hypermultiplets}

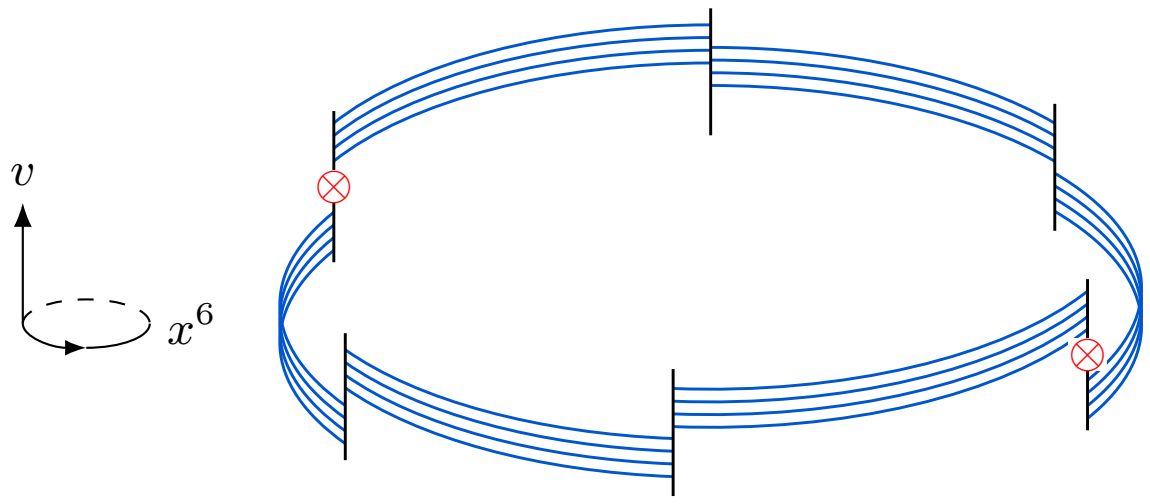
\begin{figure}[tbp]
    \centering
\begin{tikzpicture}
  \compactaxes
  \def\Dfourlevels{-.126,-.042,.042,.126}
  \def\cL{-.055}
  \def\cR{.055}
  \def\firstheight{-.35}
  \def\middleheight{.019}
  \def\lastheight{.35}
  \Dfourarc{151}{212}{\firstheight}
  \Dfourarc{212}{265}{\middleheight}
  \Dfourarc{265}{331}{\lastheight}
  \Dfourarc{331}{397}{2*\cR-\lastheight}
  \Dfourarc{37}{90}{2*\cR-\middleheight}
  \Dfourarc{90}{151}{2*\cL-(\firstheight)}
  \pgfmathsetmacro{\firstNS}{(\firstheight+\middleheight)/2}
  \pgfmathsetmacro{\secondNS}{(\middleheight+\lastheight)/2}
  \NSfiveat{212}{\firstNS}
  \NSfiveat{265}{\secondNS}
  \NSfiveat{37}{2*\cR-\secondNS}
  \NSfiveat{90}{2*\cL-(\firstNS)}
  \foreach \a/\h in {151/\cL,331/\cR}{
    \NSfiveat[.50]{\a}{\h}
    \node[orientifold] at ({4.55+2.85*cos(\a)},{1.26*sin(\a)+\h}) {$\otimes$};
  }
\end{tikzpicture}
    \caption{
Type IIA configuration for a linear quiver with gauge group $\prod_{i=1}^{r}\mathrm{SU}(n_i)$ and one antisymmetric hypermultiplet at each terminal vertex. The two red circled crosses mark the $\mathrm{O6}^{-}$-planes. The blue curves represent D4-branes and their orientifold images. D6-branes are omitted.
    }
    \label{fig:IIA-two-antisymmetrics}
\end{figure}

With an antisymmetric hypermultiplet at each terminal vertex, the brane configuration contains two
$\mathrm{O6}^{-}$-planes, each intersecting a terminal NS5-brane, as shown in Fig.~\ref{fig:IIA-two-antisymmetrics}. Using a common transverse coordinate $v$ for the two reflections, we place the $\mathrm{O6}^{-}$-planes at $(x^6,v)=(0,c_{\mathrm{L}})$ and $(L_6,c_{\mathrm{R}})$, respectively. Their reflections $R_{\mathrm{L}}:(x^6,v)\longmapsto(-x^6,2c_{\mathrm{L}}-v)$ and $R_{\mathrm{R}}:(x^6,v)\longmapsto(2L_6-x^6,2c_{\mathrm{R}}-v)$ generate an infinite chain of images because their composition is a translation,
\begin{equation}
    R_{\mathrm{R}}\circ R_{\mathrm{L}}:(x^6,v)
    \longmapsto(x^6+2L_6,v+\Delta).
\label{eq:orientifold-translation}
\end{equation}
The transverse shift $\Delta=2(c_{\mathrm{R}}-c_{\mathrm{L}})$ specifies the mass twist around the $x^6$ circle. For $\Delta=0$, the configuration repeats under $x^6\mapsto x^6+2L_6$ at fixed $v$, whereas for $\Delta\neq 0$ each period also shifts $v$ by $\Delta$.

Lifting this configuration to M-theory again yields a single smooth M5-brane wrapping a holomorphic curve
in the corresponding orientifold background. The infinite chain of images suggests a Laurent expansion in a local fiber coordinate $t$ on the cover,
\begin{equation}
    \sum_{k\in\mathbb{Z}}C_k(v)t^k=0,
\label{eq:brane-laurent}
\end{equation}
where $k$ labels the Laurent modes. 

The brane constructions suggest a close relation between the decorated theories and auxiliary finite or affine $A$-type quiver theories. We now turn to a purely field-theoretic derivation of this relation based on instanton counting.

\section{Supersymmetric gauge theories in the \texorpdfstring{$\Omega$}{Omega}-background}
\label{sec:Omega}

\subsection{Supersymmetric partition function}

We start from the supersymmetric partition function $\mathcal Z$ of the linear
quiver in the $\Omega$-background $\mathbb R^4_{\varepsilon_1,\varepsilon_2}$,
\begin{equation}
\begin{aligned}
\mathcal Z
={}&
\sum_{\bm k\in\mathbb Z_{\geq 0}^{r}}
\left[
\prod_{i=1}^{r}
\frac{1}{k_i!}
q_i^{k_i-\frac{1}{2\varepsilon_1\varepsilon_2}
\sum_{\alpha=1}^{n_i}a_{i,\alpha}^{2}}
\right]
\\
&\times
\oint_{\mathrm{loc}}
\prod_{i=1}^{r}\prod_{I=1}^{k_i}
\frac{\mathrm{d}\phi_{i,I}}{2\uppi\mathrm{i}}\,
\epsilon\left\{\mathscr I_{\bm k}\right\},
\end{aligned}
\label{eq:full-instanton-partition}
\end{equation}
where the sum is over all nonnegative instanton numbers $\bm k=(k_1,\ldots,k_r)$, $q_i=\mathrm{e}^{2\uppi\mathrm{i}\tau_i}$, and $\phi_{i,I}$ are the equivariant parameters associated with the Cartan subalgebra of the dual group $\mathrm{U}(k_i)$. Let $E_i$ be the character of the universal sheaf at vertex $i$,
\begin{equation}
E_i=
\sum_{\alpha=1}^{n_i}\mathrm{e}^{a_{i,\alpha}}
-P\sum_{I=1}^{k_i}\mathrm{e}^{\phi_{i,I}},
\quad
P=(1-\mathrm{e}^{\varepsilon_1})(1-\mathrm{e}^{\varepsilon_2}).
\label{eq:universal-sheaf-character}
\end{equation}
Then the equivariant index $\mathscr I_{\bm k}$ in the instanton sector $\bm k$ can be written as
\begin{equation}
\begin{aligned}
\mathscr I_{\bm k}
=\frac{1}{P^\vee}\Bigg(
&\sum_{i=1}^{r}E_iE_i^\vee
-\sum_{i=1}^{r}\sum_{f=1}^{w_i}\mathrm{e}^{m_{i,f}}E_i
\\
&-\sum_{i=1}^{r-1}\mathrm{e}^{m_i}E_{i+1}E_i^\vee
-\sum_A
\mathrm{e}^{M_A}\wedge^2 E_{i_A}
\Bigg).
\end{aligned}
\label{eq:equivariant-index}
\end{equation}
Here $X^\vee$ denotes the dual of a character $X$ and $X^{[p]}$ its image under the $p$th Adams operation, so $\wedge^2 X=(X^2-X^{[2]})\mathbin{/}2$.
The operator $\epsilon$ converts additive weights into a product,
\begin{equation}
\epsilon\{\sum_\ell d_\ell \mathrm{e}^{\xi_\ell}\}=\operatorname{Reg}\prod_\ell^{\prime}\xi_\ell^{d_\ell},
\end{equation}
where $\operatorname{Reg}$ denotes $\zeta$-function regularization of infinite
products. The prime omits the
$k_i$ Cartan zero weights of each dual group $\mathrm U(k_i)$ arising from
the diagonal terms $I=J$ in the vector multiplet index. The corresponding
Cartan variables are integrated explicitly in
Eq.~\eqref{eq:full-instanton-partition}, with the contour fixed by
the equivariant localization prescription
\cite{Nekrasov:2002qd,Shadchin:2004yx}.

To take the flat-space limit $\varepsilon_1,\varepsilon_2\to0$, we write
$E_i$ as a formal integral,
\begin{equation}
E_{i}=\int_{\mathbb{R}}\mathrm{e}^{x}\,\rho_{i}(x)\,\mathrm{d}x,\label{eq:E-density-character}
\end{equation}
where the density functions are given by
\begin{equation}
\begin{aligned}
\rho_i(x)={}&\sum_{\alpha=1}^{n_i}\updelta(x-a_{i,\alpha})\\
 &-\prod_{s=1}^2(1-\mathrm{e}^{-\varepsilon_s\partial_x})
 \sum_{I=1}^{k_i}\updelta(x-\phi_{i,I}).
\end{aligned}
\end{equation}
The second moment is
\begin{equation}
\int x^2\rho_i(x)\,\mathrm{d}x=\sum_\alpha a_{i,\alpha}^2-2\varepsilon_1\varepsilon_2 k_i,
\end{equation}
which is the total exponent of $q_i$ in
Eq.~\eqref{eq:full-instanton-partition} upon multiplication by $-1\mathbin{/}(2\varepsilon_1\varepsilon_2)$.

At weak coupling we label the physical cuts $\mathcal I_{i,\alpha}$ by the Coulomb parameters
$a_{i,\alpha}$ to which they shrink as the couplings vanish. On these cuts we impose
\begin{equation}
\int_{\mathcal{I}_{i,\alpha}}\rho_i(x)\,\mathrm{d}x=1,\qquad \int_{\mathcal{I}_{i,\alpha}}x\rho_i(x)\,\mathrm{d}x=a_{i,\alpha}.
\label{period_relation_c3}
\end{equation}

In the flat-space limit, 
\begin{equation}
    \mathcal F_{\mathrm{SW}}=-\lim_{\varepsilon_1,\varepsilon_2\to0}
\varepsilon_1\varepsilon_2\ln\mathcal Z,
\end{equation}
and the partition function has the asymptotic form
\begin{equation}
    \mathcal{Z} \sim 
    \int\prod_{i=1}^{r}\mathcal{D}\rho_i\,
    \exp\left(
        -\frac{\mathcal{F}[\rho]+\mathrm{O}(\varepsilon_1,\varepsilon_2)}
        {\varepsilon_1\varepsilon_2}
    \right),
    \label{eq:functional-integral}
\end{equation}
where
\begin{equation}
\begin{split}\mathcal{F}[\rho]&=-\sum_i\iint\rho_{i}(x)\rho_{i}(y)\mathcal{K}(x-y)\,\mathrm{d}x\,\mathrm{d}y\\
 & +\sum_{i<r}\iint\rho_{i+1}(x)\rho_{i}(y)\mathcal{K}(x-y+m_{i})\,\mathrm{d}x\,\mathrm{d}y\\
 & +\sum_i\int\rho_{i}(x)\left[\frac{x^{2}}{2}\ln q_i+\sum_f\mathcal{K}(x+m_{i,f})\right]\,\mathrm{d}x\\
 & +\frac{1}{2}\sum_A\iint\rho_{i_A}(x)\rho_{i_A}(y)\mathcal{K}(x+y+M_{A})\,\mathrm{d}x\,\mathrm{d}y\\
 & -\frac{1}{2}\sum_A\int\rho_{i_A}(x)\mathcal{K}(2x+M_{A})\,\mathrm{d}x,\label{eq:complete-density-functional}
\end{split}
\end{equation}
and
\begin{equation}
\mathcal{K}(x)=\frac{x^2}{4}\ln x^2 -\frac{3x^2}{4}.
\end{equation}

\subsection{Gauge amplitudes and analytic continuation}

In the flat-space limit, the functional integral in Eq.~\eqref{eq:functional-integral} is dominated by the saddle-point density $\rho_*$ subject to the constraints in Eq.~\eqref{period_relation_c3}. Imposing these constraints via Lagrange multipliers $b_{i,\alpha}$ and $a_{i,\alpha}^{\mathrm{D}}$, we form the augmented functional
\begin{equation}
\begin{split}\tilde{\mathcal{F}}[\rho]=\mathcal{F}[\rho] & +\sum_{i,\alpha}b_{i,\alpha}\left(1-\int_{\mathcal{I}_{i,\alpha}}\rho_{i}(x)\,\mathrm{d}x\right)\\
 & +2\uppi\mathrm{i}\sum_{i,\alpha}a_{i,\alpha}^{\mathrm{D}}\left(a_{i,\alpha}-\int_{\mathcal{I}_{i,\alpha}}x\rho_{i}(x)\,\mathrm{d}x\right).\label{eq:constrained-density-functional}
\end{split}
\end{equation}
At the saddle point, the prepotential is $\mathcal{F}_{\mathrm{SW}}=\mathcal F[\rho_*]$. We henceforth write $\rho$ for the saddle-point density. Stationarity with respect to variations on each physical cut gives
\begin{equation}
  \frac{\updelta\mathcal F[\rho]}{\updelta\rho_i(z)}
  = b_{i,\alpha}+2\uppi\mathrm{i}\,z\,a^{\mathrm{D}}_{i,\alpha},
  \qquad z\in\mathcal I_{i,\alpha}.
\label{eq:first-variation-density}
\end{equation}
Differentiating twice with respect to $z$ eliminates the Lagrange
multipliers. On the real slice $\mathcal K''(z)=\ln|z|$ fixes the real
part of each logarithm. For the holomorphic equations we fix the signs of
the arguments as displayed below and continue the logarithms on local
branches, working modulo $2\uppi\mathrm{i}$. This gives the limit-shape equations
\begin{equation}
\begin{split}
0={}&-2\fint\rho_i(y)\ln(z-y)\,\mathrm{d}y+\ln q_i\\
 &+\int\rho_{i-1}(y)\ln(z-y+m_{i-1})\,\mathrm{d}y\\
 &+\int\rho_{i+1}(y)\ln(z-y-m_i)\,\mathrm{d}y\\
 &+\sum_f\ln(z+m_{i,f})-2\sum_{A:i_A=i}\ln(2z+M_A)\\
 &+\sum_{A:i_A=i}\int\rho_i(y)\ln(z+y+M_A)\,\mathrm{d}y,
\end{split}
\label{eq:second-variation-density}
\end{equation}
where $\fint$ denotes the average of the two boundary values of the
logarithmic integral.
We omit terms associated with absent neighbors throughout.

To encode the saddle-point data analytically, we introduce the amplitude functions
\begin{equation}
\begin{aligned}
\mathcal Y_i(x)&=\exp\big(\langle\operatorname{tr}(\ln(x-\varphi_i))\rangle\big)\\
 &=\exp\left(\int\rho_i(z)\ln(x-z)\,\mathrm{d}z\right),
\end{aligned}
\label{eq:amplitude-definition}
\end{equation}
whose logarithms generate the vacuum expectation values of the single-trace chiral
operators $\operatorname{tr}(\varphi_i^n)$ in their large-$x$ expansion.
We normalize $\mathcal Y_i(x)\sim x^{n_i}$ at infinity and assume that
the physical cuts $\mathcal C_i=\bigcup_\alpha\mathcal I_{i,\alpha}$ are
separated from the reflection centers $x=-M_A\mathbin{/}2$ at $i=i_A$.
Using these branches for the neighboring amplitudes, we exponentiate
the limit-shape equations to obtain
\begin{equation}
\begin{split}\mathcal{Y}_{i}^{+}(x)\mathcal{Y}_{i}^{-}(x)={} & \mathsf{P}_{i}(x)\mathcal{Y}_{i-1}(x+m_{i-1})\mathcal{Y}_{i+1}(x-m_{i})\\
 & \times\prod_{A:i_A=i}\frac{\mathcal{Y}_{i}(-x-M_{A})}{(2x+M_{A})^{2}},\qquad x\in\mathcal C_i,
\end{split} \label{eq:decorated-iweyl-local-rule}
\end{equation}
where $\mathcal Y_i^\pm(x)=\mathcal Y_i(x\pm\mathrm{i}0)$, and 
\begin{equation}
    \mathsf{P}_i(x)=\tilde{q}_i\prod_f(x+m_{i,f}).
\end{equation}
A change of logarithmic branch by $2\uppi\mathrm{i}$ on an entire
neighboring cut drops out upon exponentiation because that cut has
unit weight by Eq.~\eqref{period_relation_c3}. In the reflected terms,
reversing the sign of the argument gives $(-1)^{n_i}\mathcal Y_i(-x-M_A)$
since $\int\rho_i(y)\,\mathrm{d}y=n_i$. We thus set $\tilde q_i=(-1)^{h_i n_i}q_i$.
When decoupling fundamental flavors, we keep the product of $\tilde{q}_i$ and their masses fixed and denote this product again by $\tilde{q}_i$.

By Eq.~\eqref{eq:decorated-iweyl-local-rule}, either boundary value $\mathcal Y_i^\pm(x)$ determines the other, giving the analytic continuation across the cut,
\begin{equation}
\begin{split}
\mathcal{Y}_i(x)\mapsto
    \mathsf s_i[\mathcal{Y}_i(x)]
    ={}& \frac{\mathsf{P}_i(x)}{\mathcal{Y}_i(x)}
    \mathcal{Y}_{i-1}(x+m_{i-1})
    \mathcal{Y}_{i+1}(x-m_i)\\
    &\times
    \prod_{A:i_A=i}
    \frac{\mathcal{Y}_i(-x-M_A)}
         {(2x+M_A)^2}.
\end{split}
\label{eq:decorated-iweyl-reflection}
\end{equation}
At a fixed base point, $\mathsf s_i$ continues the local branch of $\mathcal Y_i$
across the specified cut, leaving the neighboring and reflected amplitudes on their
original branches. Hence $\mathsf s_i^2=1$. These transformations are called iWeyl reflections. Together with
the corresponding continuations across the image cuts, they generate the iWeyl group
${}^{\mathrm{i}}\mathcal W$.

From Eq.~\eqref{eq:decorated-iweyl-reflection} we form the combination
$\mathcal{Y}_i(x)+\mathsf s_i[\mathcal{Y}_i(x)]$,
which is invariant under \(\mathsf s_i\) and hence continuous across $\mathcal I_{i,\alpha}$.
To cancel the jumps across the neighboring and reflected cuts as well, we follow the
orbit of $\mathcal Y_i$ and construct invariants of the full iWeyl group.

\section{Antisymmetric hypermultiplet at one terminal vertex}
\label{sec:SW1}

We first consider the quiver in Fig.~\ref{fig:physical-decorations}(b),
with an antisymmetric hypermultiplet of mass $M_{\mathrm{R}}$ at the right terminal vertex.

\subsection{iWeyl transformations}
\label{sec:ana_1_construct}

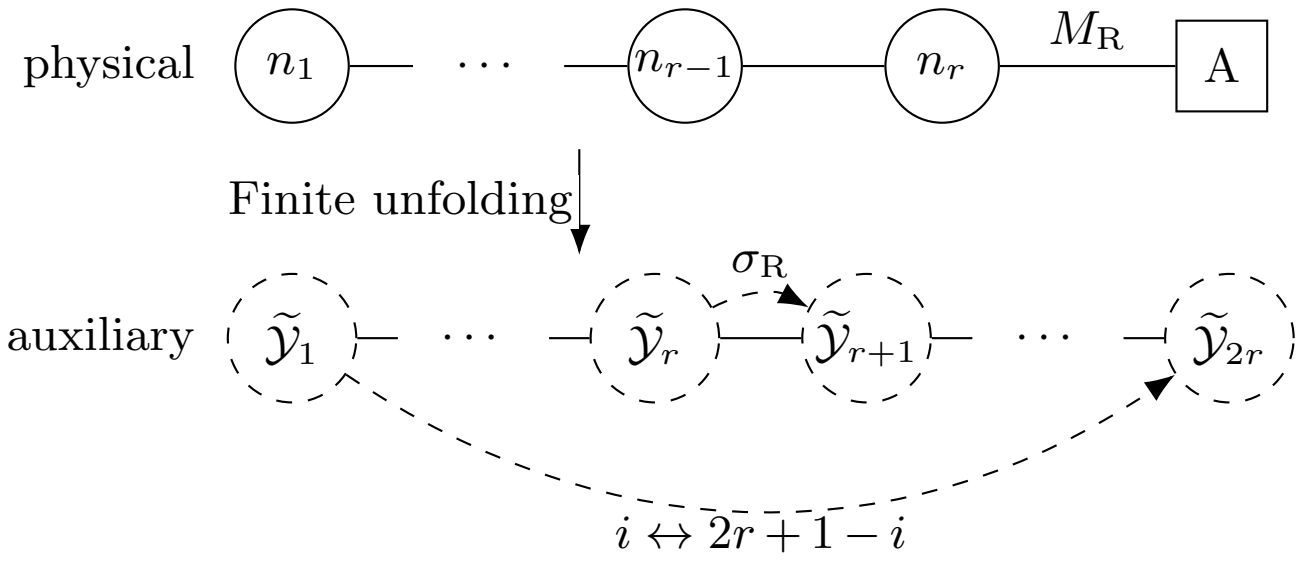
\begin{figure*}
  \begin{tikzpicture}
  \node[row label] at (-0.4,1.80) {physical};
  \node[gauge node] (p1) at (0.2,1.80) {$n_1$};
  \node at (1.5,1.80) {$\cdots$};
  \node[gauge node] (pr1) at (2.8,1.80) {$n_{r-1}$};
  \node[gauge node] (pr) at (4.5,1.80) {$n_r$};
  \node[tensor node,minimum width=6mm] (pas) at (6.35,1.80) {$\mathrm A$};
  \draw (p1)--(1.0,1.80);
  \draw (2.0,1.80)--(pr1);
  \draw (pr1)--(pr);
  \draw (pr)--node[edge label] {$M_{\mathrm{R}}$}(pas);

  \draw[-{Latex[length=2mm]}] (2.10,1.25)--node[left,inner sep=1pt,fill=white]{Finite unfolding}(2.10,0.55);

  \node[row label] at (-0.4,0) {auxiliary};
  \node[mirror node] (y1) at (0.2,0) {$\widetilde{\mathcal Y}_1$};
  \node at (1.4,0) {$\cdots$};
  \node[mirror node] (yr) at (2.6,0) {$\widetilde{\mathcal Y}_r$};
  \node[mirror node] (yrp) at (4.0,0) {$\widetilde{\mathcal Y}_{r+1}$};
  \node at (5.2,0) {$\cdots$};
  \node[mirror node] (y2r) at (6.4,0) {$\widetilde{\mathcal Y}_{2r}$};
  \draw (y1)--(0.9,0);
  \draw (1.9,0)--(yr);
  \draw (yr)--(yrp);
  \draw (yrp)--(4.7,0);
  \draw (5.7,0)--(y2r);
  \draw[-{Latex[length=2mm]},dashed,bend left=28] (yr) to node[above] {$\sigma_{\mathrm{R}}$} (yrp);
  \draw[-{Latex[length=2mm]},dashed,bend right=34] (y1) to node[below,inner sep=1pt] {$i\leftrightarrow 2r+1-i$} (y2r);
\end{tikzpicture}
\caption{Unfolding the physical quiver (top) into an auxiliary $A_{2r}$ quiver (bottom).}
\label{fig:one-ended-unfolding}
\end{figure*}

To bring the neighboring amplitudes in Eq.~\eqref{eq:decorated-iweyl-reflection}
to a common argument, we set $\mu_1=0$, $\mu_{i+1}-\mu_i=m_i$ and define
\begin{equation}
\begin{aligned}
 \widetilde{\mathcal Y}_i(x)&=\mathcal Y_i(x-\mu_i),\\
 \widetilde{\mathsf P}_i(x)&=
 \frac{\mathsf P_i(x-\mu_i)}{\prod_{A:i_A=i}[2(x-\mu_i)+M_A]^2}.
\end{aligned}
\label{eq:class-I-shift}
\end{equation}
At the right terminal vertex, the factor
$\mathcal Y_r(-x+\mu_r-M_{\mathrm{R}})=\widetilde{\mathcal Y}_r(\sigma_{\mathrm{R}}(x))$,
with $\sigma_{\mathrm{R}}(x)=2\mu_r-M_{\mathrm{R}}-x$, plays the role of the missing neighbor.
Identifying it with $\widetilde{\mathcal Y}_{r+1}(x)$ and reflecting the
remaining vertices as in Fig.~\ref{fig:one-ended-unfolding}, we obtain
\begin{equation}
\begin{aligned}
 \widetilde{\mathcal Y}_{2r+1-i}(x)&=\widetilde{\mathcal Y}_i(\sigma_{\mathrm{R}}(x)),\\
 \widetilde{\mathsf P}_{2r+1-i}(x)&=\widetilde{\mathsf P}_i(\sigma_{\mathrm{R}}(x)),
 \qquad 1\le i\le r.
\end{aligned}
\label{eq:unfolded-reflection-constraint}
\end{equation}
For separated cuts, continuation across a cut or its image therefore
acts by the standard $A_{2r}$ iWeyl reflection
\begin{equation}
 \mathsf s_i:\quad \widetilde{\mathcal Y}_i\longmapsto
 \widetilde{\mathsf P}_i
 \frac{\widetilde{\mathcal Y}_{i-1}\widetilde{\mathcal Y}_{i+1}}
      {\widetilde{\mathcal Y}_i},
 \qquad 1\le i\le 2r,
 \label{eq:ordinary-A2r-reflection}
\end{equation}
with $\widetilde{\mathcal Y}_0=\widetilde{\mathcal Y}_{2r+1}=1$.

\subsection{Fundamental characters}
\label{sec:construct_iweyl_inv_1}

Following~\cite{Nekrasov:2012xe}, we introduce the
$2r+1$ sheet functions
\begin{equation}
 \mathfrak t_i=
 \left(\prod_{j=1}^{i-1}\widetilde{\mathsf P}_j\right)
 \frac{\widetilde{\mathcal Y}_i}{\widetilde{\mathcal Y}_{i-1}},
\qquad 1\le i\le 2r+1.
 \label{eq:finite-sheet-functions}
\end{equation}
Since $\mathfrak t_{i+1}\mathbin{/}\mathfrak t_i=
\mathsf s_i[\widetilde{\mathcal Y}_i]\mathbin{/}\widetilde{\mathcal Y}_i$,
each $\mathsf s_i$ exchanges sheets $i$ and $i+1$. For $1\le k\le 2r$,
the fundamental iWeyl characters are therefore the normalized elementary
symmetric polynomials
\begin{equation}
\begin{aligned}
 T_k&=A_k^{-1}e_k(\mathfrak t_1,\ldots,\mathfrak t_{2r+1}),\\
 A_k&=\prod_{j=1}^{k-1}\widetilde{\mathsf P}_j^{\,k-j},
 \qquad A_0=A_1=1.
\end{aligned}
\label{eq:finite-characters}
\end{equation}
In this normalization the first $k$ sheets contribute
$\widetilde{\mathcal Y}_k$ to $T_k$, while every other term carries at
least one explicit power of a coupling. For sheets regular at simple
branch points and meromorphic off the cuts, $T_k$ is meromorphic in $x$
because sheet exchanges leave it invariant.

The reflection in Eq.~\eqref{eq:unfolded-reflection-constraint} pairs
the sheets, so taking complementary subsets in $e_k$ gives
\begin{equation}
\begin{aligned}
 \mathfrak t_i(x)\mathfrak t_{2r+2-i}(\sigma_{\mathrm{R}}(x))
 &=\prod_{j=1}^{2r}\widetilde{\mathsf P}_j(x),\\
T_{2r+1-k}(x)&=T_k(\sigma_{\mathrm{R}}(x)),
\end{aligned}
\label{eq:paired-characters}
\end{equation}
so the first $r$ characters determine all the others.

\subsection{Seiberg-Witten curve and physical periods}
\label{sec:physical-cycles}

The characteristic polynomial of the sheets gives the SW curve
\begin{equation}
\begin{aligned}
 0&=\prod_{i=1}^{2r+1}(t-\mathfrak t_i(x))\\
  &=\sum_{k=0}^{2r+1}(-1)^k A_k(x)T_k(x)t^{2r+1-k},
\end{aligned}
\label{eq:finite-characteristic-relation}
\end{equation}
with $T_0=T_{2r+1}=1$ and $\lambda=x\,\mathrm{d}\ln t$.
In the coordinates $v=x-\mu_r+M_{\mathrm{R}}\mathbin{/}2$ and
$t_{\mathrm B}=-t\mathbin{/}\prod_{j=1}^r\widetilde{\mathsf P}_j(x)$,
Eq.~\eqref{eq:paired-characters} realizes the orientifold involution
$(t_{\mathrm B},v)\mapsto(t_{\mathrm B}^{-1},-v)$ of Eq.~\eqref{eq:brane-single}.
Dividing the transformed polynomial by
$-A_{r+1}(x)(\prod_{j=1}^r\widetilde{\mathsf P}_j(x))^r$
sets the coefficient of $t_{\mathrm B}^r$ to $T_{r+1}(x)$.
The paired coefficients then satisfy $B_j(v)=B_{2r+1-j}(-v)$
by Eqs.~\eqref{eq:finite-characters} and~\eqref{eq:paired-characters}.

Since Eq.~\eqref{eq:unfolded-reflection-constraint} fixes the reflected
cuts, we choose the physical cycles at $1\le i\le r$. For $\alpha<n_i$,
let $\mathcal A_{i,\alpha}$ encircle $\mathcal I_{i,\alpha}+\mu_i$
counterclockwise on sheet $i$ and let $\mathcal B_{i,\alpha}$ run from a
branch point of cut $n_i$ to one of cut $\alpha$ on sheet $i$ and return
along the same path on sheet $i+1$. Their periods are
\begin{equation}
\begin{aligned}
 \frac{1}{2\uppi\mathrm{i}}\oint_{\mathcal A_{i,\alpha}}\lambda
 &=a_{i,\alpha}+\mu_i,\\
 \frac{1}{2\uppi\mathrm{i}}\oint_{\mathcal B_{i,\alpha}}\lambda
 &=a^{\mathrm{D}}_{i,\alpha}-a^{\mathrm{D}}_{i,n_i}.
\end{aligned}
\label{eq:physical-periods}
\end{equation}
The electric period follows from Eq.~\eqref{period_relation_c3} provided
$\mathfrak t_i\mathbin{/}\widetilde{\mathcal Y}_i$ is regular and nonzero near the cut.
At weak coupling we choose the magnetic path to avoid the other cuts and
the zeros and poles of the sheets. If $\mathfrak t_{i+1}\mathbin{/}\mathfrak t_i$
has zero winding along this path, we can choose its logarithm to vanish at
both endpoints. Integrating by parts then reduces the cycle integral to
the integral of $\ln(\mathfrak t_{i+1}\mathbin{/}\mathfrak t_i)\,\mathrm{d}x$ along the
outgoing path.
For $z=x-\mu_i$ the off-cut kernel in Eq.~\eqref{eq:second-variation-density}
identifies this logarithm with $\partial_z^2(\updelta\mathcal F\mathbin{/}\updelta\rho_i(z))$,
so the magnetic period follows from the boundary values of the first
derivative in Eq.~\eqref{eq:first-variation-density} \cite{Nekrasov:2012xe}.

To reconstruct the characters from the electric periods, we use
conformal balance on the unfolded chain,
$\deg_\infty\widetilde{\mathsf P}_i=2n_i-n_{i-1}-n_{i+1}$ with
$n_{2r+1-i}=n_i$ and $n_0=n_{2r+1}=0$, whence $T_i=\mathrm{O}(x^{n_i})$.
Fixing the principal parts at finite poles and the two leading coefficients
at infinity leaves a polynomial correction $\updelta T_i$ of degree at most
$n_i-2$ at each order. With lower orders held fixed, Eq.~\eqref{eq:finite-characters}
gives $\updelta\widetilde{\mathcal Y}_i=\updelta T_i$ at that order.
Varying the electric period on a fixed contour about a simple zero of the
classical amplitude $D_i(x)=\prod_\alpha(x-a_{i,\alpha}-\mu_i)$ and integrating
by parts, we obtain
\begin{equation}
\updelta a_{i,\alpha}
=-\underset{x=a_{i,\alpha}+\mu_i}{\operatorname{Res}}\,
 \frac{\updelta T_i(x)}{D_i(x)}\,\mathrm{d}x.
\label{eq:period-residue}
\end{equation}
Thus the $n_i-1$ differences between the prescribed and trial periods
for $\alpha<n_i$ fix $\updelta T_i$ by polynomial interpolation.

\subsection{The \texorpdfstring{$\mathrm{SU}(N)$}{SU(N)} theory with one antisymmetric hypermultiplet}
\label{sec:match1}

For $r=1$ and $n_1=N$, the pairing in Eq.~\eqref{eq:paired-characters}
reduces Eq.~\eqref{eq:finite-characteristic-relation} to the cubic
\begin{equation}
\begin{aligned}
0={}&t^3-t^2T_1(x)+t\widetilde{\mathsf P}_1(x)T_1(\sigma_{\mathrm{R}}(x))\\
 &-\widetilde{\mathsf P}_1(x)^2\widetilde{\mathsf P}_1(\sigma_{\mathrm{R}}(x)),
\end{aligned}
\label{eq:one-end-SU-SW-curve}
\end{equation}
where $\sigma_{\mathrm{R}}(x)=-x-M_{\mathrm{R}}$ and
$\widetilde{\mathsf P}_1(x)=\mathsf P_1(x)\mathbin{/}(2x+M_{\mathrm{R}})^2$.

With $v=x+M_{\mathrm{R}}\mathbin{/}2$ and $j(v)=\mathsf P_1(x)\mathbin{/}4$, the orientifold
conditions~\cite{Landsteiner:1998pb} fix the
principal part of $T_1$ to be $3j(0)\mathbin{/}v^2+j'(0)\mathbin{/}v$.
To test the moment constraints in Eq.~\eqref{period_relation_c3}, we
first expand in $\tilde q_1$ on a fixed small circle about $v=0$
enclosing no Coulomb cut. We assume $D_1(-M_{\mathrm{R}}\mathbin{/}2)\ne0$ and choose
the circle small enough that $D_1$ has no zeros on or inside it.
Since $D_1$ is a simple root of the classical cubic, the expansion
of $\mathcal Y_1\mathbin{/}D_1=1+\mathrm{O}(\tilde q_1)$ has meromorphic coefficients at
$v=0$. Thus $\ln\mathcal Y_1$ has a single-valued Laurent expansion
at each order.

To determine the parity of the pole terms, we substitute the middle sheet
$v^2\mathfrak t_2=j(v)R(v)$, where $R(v)=\mathcal Y_1(\sigma_{\mathrm{R}}(x))\mathbin{/}\mathcal Y_1(x)$,
into the cubic and obtain
\begin{equation}
 j(v)R^3-j(-v)=v^2 R\big[T_1(x)R-T_1(\sigma_{\mathrm{R}}(x))\big].
\label{eq:local-ratio}
\end{equation}
With $R=1+vh$, the prescribed principal part makes the difference of
the two sides divisible by $v^3$. At zero coupling the quotient is
$R[D_1(\sigma_{\mathrm{R}}(x))-D_1(x)R]\mathbin{/}v$, whose derivative
with respect to $h$ at $v=0$ is $-D_1(-M_{\mathrm{R}}\mathbin{/}2)$. The implicit function
theorem thus gives a regular $h$ on the branch starting at
$R=D_1(\sigma_{\mathrm{R}}(x))\mathbin{/}D_1(x)$. Since $\ln R(v)$ is regular and equals
$\ln\mathcal Y_1(\sigma_{\mathrm{R}}(x))-\ln\mathcal Y_1(x)$, the principal part
of $\ln\mathcal Y_1$ is even in $v$ at each order.

The local moments $(2\uppi\mathrm{i})^{-1}\oint v^m\,\mathrm{d}\ln\mathcal Y_1$
therefore vanish for $m=0$ by single-valuedness of the logarithm and
for $m=1$ by the absence of a $1\mathbin{/}v$ term. Deforming a contour
past the fixed point therefore leaves the total weight and first moment
unchanged, as required by Eq.~\eqref{period_relation_c3} and the
tracelessness condition.

For $m_{1,1}=m_{1,2}=M_{\mathrm{R}}\mathbin{/}2$, two flavor factors cancel the denominator.
Decoupling the remaining flavors gives $\widetilde{\mathsf P}_1=\tilde q_1\mathbin{/}4$,
so on the branch with polynomial $T_1$ we recover the saddle-point
curve in~\cite{Shadchin:2005cc}.

\section{Antisymmetric hypermultiplets at both terminal vertices}
\label{sec:SW2}

We now add an antisymmetric hypermultiplet of mass $M_{\mathrm{L}}$ at the left
terminal vertex and adjust the fundamental matter to maintain conformal
balance, as in Fig.~\ref{fig:physical-decorations}(c).

\subsection{The mass-twisted necklace quiver}

We use Eq.~\eqref{eq:class-I-shift} with $\partial_{\mathrm{AS}}=\{\mathrm{L},\mathrm{R}\}$.
The left reflection $\sigma_{\mathrm{L}}(x)=-x-M_{\mathrm{L}}$ now supplies the missing neighbor
of vertex $1$. Reflecting the chain successively at both ends extends
the vertex labels to all integers,
\begin{equation}
\begin{aligned}
 \widetilde{\mathcal Y}_{1-i}(x)&=\widetilde{\mathcal Y}_i(\sigma_{\mathrm{L}}(x)),\\
 \widetilde{\mathcal Y}_{2r+1-i}(x)&=\widetilde{\mathcal Y}_i(\sigma_{\mathrm{R}}(x)),
 \qquad i\in\mathbb Z,
\end{aligned}
\label{eq:cover-amplitudes}
\end{equation}
with identical relations for $\widetilde{\mathsf P}_i$.
Identifying $v=x$ gives $c_{\mathrm{L}}=-M_{\mathrm{L}}\mathbin{/}2$ and $c_{\mathrm{R}}=\mu_r-M_{\mathrm{R}}\mathbin{/}2$.
The composition $\sigma_{\mathrm{R}}(\sigma_{\mathrm{L}}(x))=x+\Delta$ thus reproduces
Eq.~\eqref{eq:orientifold-translation}, with
\begin{equation}
 \Delta=M_{\mathrm{L}}-M_{\mathrm{R}}+2\sum_{i=1}^{r-1}m_i.
 \label{eq:total-mass-twist}
\end{equation}
Increasing $i$ by $2r$ composes the reflections on the argument in the
opposite order, so $\widetilde{\mathcal Y}_{i+2r}(x)=
\widetilde{\mathcal Y}_i(x-\Delta)$ and likewise for $\widetilde{\mathsf P}_i$.
The unfolded chain is thus the cover of an $\widehat A_{2r-1}$ necklace
quiver with mass twist $\Delta$.

\subsection{Affine characters}

On the cover the mass twist enters through the identification of
vertices one period apart, so each local iWeyl reflection has the
same form as in Eq.~\eqref{eq:ordinary-A2r-reflection}. We can therefore
extend the sheet functions and weights to $i\in\mathbb Z$ by rewriting
Eqs.~\eqref{eq:finite-sheet-functions} and~\eqref{eq:finite-characters} as
\begin{equation}
 \mathfrak t_i=\frac{A_i\widetilde{\mathcal Y}_i}
 {A_{i-1}\widetilde{\mathcal Y}_{i-1}},
 \qquad
 A_{i+1}A_{i-1}=\widetilde{\mathsf P}_i A_i^2,
 \label{eq:cover-sheet-functions}
\end{equation}
with $A_0=A_1=1$. Iterating over one period gives
\begin{equation}
 \mathfrak t_{i+2r}(x)=H(x)\mathfrak t_i(x-\Delta),
 \qquad H(x)=\prod_{j=1}^{2r}\widetilde{\mathsf P}_j(x).
 \label{eq:cover-multiplier}
\end{equation}
Following~\cite{Nekrasov:2012xe}, we write the
affine characters as sums over partitions,
\begin{equation}
 T_i=\widetilde{\mathcal Y}_i
 \sum_{\eta}\prod_{a\ge1}
 \frac{\mathfrak t_{i+\eta_a-a+1}}{\mathfrak t_{i-a+1}},
 \label{eq:cover-affine-character}
\end{equation}
where $\eta_a$ is the length of row $a$, taken to be zero beyond the
last row. For separated cuts, exchanging adjacent sheets and reordering
the numerator indices permutes the partitions in the sum. Only the
exchange at $i$ changes the denominator product, precisely canceling
the transformation of $\widetilde{\mathcal Y}_i$. At $\Delta=0$ we
continue all periodic copies of a cut together.

The factor for row $a$ is the telescoping product of
$\mathfrak t_{i+b-a+1}\mathbin{/}\mathfrak t_{i+b-a}$ over its boxes $(a,b)$.
Since each ratio is symmetric in the two neighboring amplitudes, reflecting
the chain replaces $b-a$ by $a-b$, which transposes the partition.
The characters therefore obey Eq.~\eqref{eq:cover-amplitudes} with $T_i$
in place of $\widetilde{\mathcal Y}_i$, leaving $r$ independent characters.

\subsection{Seiberg-Witten geometry}

Assembling the characters into a generating function gives the SW curve
\begin{equation}
\begin{aligned}
 0&=\widetilde{\mathcal Y}_0
 \prod_{i=1}^{\infty}
 \left(1-\frac{\mathfrak t_i}{t}\right)
 \left(1-\frac{t}{\mathfrak t_{1-i}}\right)\\
 &=\sum_{k\in\mathbb Z}(-t)^{-k}A_k(x)T_k(x).
\end{aligned}
 \label{eq:two-end-regularized-determinant}
\end{equation}
Here $\lambda=x\,\mathrm{d}\ln t$. To expand the product, start with the set
of indices $j\le0$ and add $i$ or remove $1-i$ when selecting
$-\mathfrak t_i\mathbin{/}t$ or $-t\mathbin{/}\mathfrak t_{1-i}$, respectively.
At fixed power $(-t)^{-k}$ the resulting indices in decreasing order are
$k-a+1+\eta_a$ for a unique partition $\eta$. The empty partition gives
$A_k\widetilde{\mathcal Y}_k$ and Eq.~\eqref{eq:cover-affine-character}
supplies the relative weights.
Since $A_k$ has total degree $k(k-1)\mathbin{/}2$ in the couplings and each box
raises the lowest degree by one, only finitely many terms contribute
at each order. In Eq.~\eqref{eq:brane-laurent} this gives
$C_k=(-1)^k A_{-k}T_{-k}$.

Since the left reflection inverts $\mathfrak t_1$ by exchanging
$\widetilde{\mathcal Y}_1$ and $\widetilde{\mathcal Y}_0$, the recursion in
Eq.~\eqref{eq:cover-sheet-functions} gives
$\mathfrak t_{2-i}(\sigma_{\mathrm{L}}(x))=1\mathbin{/}\mathfrak t_i(x)$. Using
$\sigma_{\mathrm{R}}(x)-\Delta=\sigma_{\mathrm{L}}(x)$ and $H(\sigma_{\mathrm{R}}(x))=H(x)$ in
Eq.~\eqref{eq:cover-multiplier}, we obtain both spectral involutions,
\begin{equation}
\begin{aligned}
 (x,t)&\longmapsto(\sigma_{\mathrm{L}}(x),1\mathbin{/}t),\\
 (x,t)&\longmapsto(\sigma_{\mathrm{R}}(x),H(x)\mathbin{/}t).
\end{aligned}
\label{eq:spectral-reflections}
\end{equation}
Applying the left reflection first and the right reflection second
sends sheet $i$ to sheet $i+2r$ and maps $(x,t)$ to
$(x+\Delta,H(x+\Delta)t)$, since $H(\sigma_{\mathrm{L}}(x))=H(x+\Delta)$.

The ratios of adjacent sheets retain the same form, so
Eq.~\eqref{eq:physical-periods} gives the physical periods on the cover
under the assumptions of Sec.~\ref{sec:physical-cycles}. Conformal balance makes each box
factor $\mathrm{O}(1)$ at infinity, while the empty partition contributes
$\widetilde{\mathcal Y}_i$. Thus the interpolation formula in
Eq.~\eqref{eq:period-residue} applies at each order once the principal
parts at finite poles and the two leading coefficients at infinity are fixed.

At $\Delta=0$, grouping the factors in
Eq.~\eqref{eq:two-end-regularized-determinant} by their indices modulo
$2r$ and using Eq.~\eqref{eq:cover-multiplier} gives
\begin{equation}
 0=\widetilde{\mathcal Y}_0(x)\prod_{a=1}^{2r}
 \theta\!\left(\frac{\mathfrak t_a(x)}{t};H(x)\right),
 \label{eq:zero-twist-product}
\end{equation}
where $\theta(z;H)=\prod_{n\ge0}(1-H^n z)(1-H^{n+1}\mathbin{/}z)$.
The multiplier $H(x)$ can still depend on $x$.

\subsection{The \texorpdfstring{$\mathrm{SU}(N)$}{SU(N)} theory with two antisymmetric hypermultiplets}
\label{sec:match2}

For $r=1$ and $n_1=N$, the auxiliary quiver is $\widehat A_1$, with
$\Delta=M_{\mathrm{L}}-M_{\mathrm{R}}$ and
\begin{equation}
 \widetilde{\mathsf P}_1(x)=
 \frac{\mathsf P_1(x)}{(2x+M_{\mathrm{L}})^2(2x+M_{\mathrm{R}})^2}.
\end{equation}
Multiplying Eq.~\eqref{eq:two-end-regularized-determinant} by $-t$ and
retaining the five central modes $|k-1|\le2$, we obtain
\begin{equation}
\begin{aligned}
0={}&t^2\widetilde{\mathsf P}_0 T_1(x+\Delta)
 -t T_1(\sigma_{\mathrm{L}}(x))+T_1(x)\\
 &-\frac{\widetilde{\mathsf P}_1}{t}T_1(\sigma_{\mathrm{R}}(x))
 +\frac{\widetilde{\mathsf P}_1^2\widetilde{\mathsf P}_2}{t^2}T_1(x-\Delta),
\end{aligned}
\label{eq:five-modes}
\end{equation}
where $\widetilde{\mathsf P}_0(x)=\widetilde{\mathsf P}_1(\sigma_{\mathrm{L}}(x))$ and
$\widetilde{\mathsf P}_2(x)=\widetilde{\mathsf P}_1(\sigma_{\mathrm{R}}(x))$.
After decoupling to $w_1\le3$, we compare the five coefficients with
those of the effective quartic of Ennes et al.~\cite{Ennes:1999rn}.
The two expressions agree coefficient by coefficient at leading
order in $L$ under the identification
\begin{equation}
 t=-\frac{L\prod_f(x+m_{1,f})}{(x+M_{\mathrm{L}}\mathbin{/}2)^2\,t_{\mathrm{ENRS}}},
 \qquad L^2=\tilde q_1\mathbin{/}16,
\end{equation}
where $t_{\mathrm{ENRS}}$ denotes the spectral coordinate of that reference
and we set $L^2=\varLambda^{4-w_1}$ and $(m_1,m_2,M_f)=(M_{\mathrm{L}}\mathbin{/}2,M_{\mathrm{R}}\mathbin{/}2,m_{1,f})$.

For four flavors with $2m_{1,f}=M_{\mathrm{L}}=M_{\mathrm{R}}$, the twist vanishes and
all $\widetilde{\mathsf P}_i$ reduce to $\tilde q_1\mathbin{/}16$, so the multiplier
in Eq.~\eqref{eq:zero-twist-product} is constant. Setting $j=k-1$ in the full series
multiplied by $-t$, we obtain
$(-t)^{-j}A_{j+1}=q^{j^2\mathbin{/}4}\mathrm{e}^{\beta jz}$ with
$q=(\tilde q_1\mathbin{/}16)^2$ and $\mathrm{e}^{\beta z}=-\sqrt{\tilde q_1\mathbin{/}16}\mathbin{/}t$.
Summing over even and odd $j$ gives the theta-function weights of
$T_1(x)$ and $T_1(\sigma_{\mathrm{R}}(x))$, respectively, as in~\cite{Ennes:Elliptic}.

\begin{acknowledgments}
We thank Rui-Dong Zhu for discussions.
This research was supported by the National Natural Science Foundation of China under Grant No. 12475073, and by National Science Foundation of China under Grant No. 12547104.
\end{acknowledgments}

\section*{AI disclosure statement}

The research was completed around November 2025, before the research-level AI tools became available. The results of this work were first presented by XZ on December 2, 2025 at Soochow University, and later by XC and JC in the poster session at Strings 2026. The writing of the paper was delayed for no particular reason. The latest research-level AI tools were used for proof-reading. The authors take full responsibility for the content.

\appendix*

\section{Conformal linear quivers with antisymmetric matter at an interior vertex}

To determine which conformal linear quivers admit antisymmetric matter
at an interior vertex, we return to the one-loop balance condition
of Sec.~\ref{sec:quiver} \cite{Bhardwaj:2013qia}. For fixed vertex labels
$n_i$ and antisymmetric multiplicities $h_i$, the numbers $w_i$ of
fundamental hypermultiplets are nonnegative precisely when
\begin{equation}
2n_i-n_{i-1}-n_{i+1}
\ge
(n_i-2)h_i,
\label{eq:one_loop_beta_app}
\end{equation}
with $n_0=n_{r+1}=0$. We take $n_i\ge2$ and require $n_i\ge4$ whenever
$h_i>0$. We first classify quivers with one antisymmetric hypermultiplet
up to reversal of the chain, then determine where a second can be added.
\begin{table*}
\caption{Linear quivers with antisymmetric matter. A box marks the vertex carrying the first
antisymmetric hypermultiplet. Red entries mark possible locations of a second one, subject to the
conditions in the text.}
\label{tab:quiver-classification}
\begin{ruledtabular}
\begin{tabular}{ccc}
Quiver & Vertex labels $(n_1,n_2,\ldots)$ & Note\\
\colrule
\begin{tikzpicture}[baseline=(current bounding box.center)]
    \node[qmatter] (A) at (0,0) {$\mathrm A$};
    \node[qgauge] (n1) at (0.9,0) {};
    \node[qgauge] (n2) at (1.8,0) {};
    \node at (2.7,0) {$\cdots$};
    \draw (A)--(n1)--(n2);
    \path (0,-0.45) (0,0.45);
\end{tikzpicture}
&
Terminal vertex, subject to Eq.~\eqref{eq:one_loop_beta_app}
&
\\
\colrule

\begin{tikzpicture}[baseline=(current bounding box.center)]
    \node[qgauge] (n1) at (0,0) {};
    \node[qgauge] (n2) at (0.9,0) {};
    \node[qmatter] (A) at (0.9,0.9) {$\mathrm A$};
    \node[qgauge] (n3) at (1.8,0) {};
    \node at (2.7,0) {$\cdots$};
    \draw (n1)--(n2)--(n3);
    \draw (n2)--(A);
    \path (0,-0.45) (0,1.35);
\end{tikzpicture}
&
\(
\begin{aligned}
&(2,4,\ldots,\textcolor{red}{4}),\quad
  (2,4,\ldots,\textcolor{red}{4},2),\\
&(2,4,\ldots,4,3),\quad (2,4,\ldots,4,3,2)
\end{aligned}
\)
&
\shortstack{$r\ge4$ ($r\ge5$ for the last sequence),\\at least two consecutive $4$'s}
\\
\colrule

\interiorquiver{3}{2}
&
\(
(n_1,n_2,n_3)\;
\left\{
\begin{aligned}
&n_2\leq 2n_1,\\
&n_2\leq 2n_3,\\
&n_1+n_3\leq n_2+2.
\end{aligned}
\right.
\)
&
effectively a decorated $D_3$ theory
\\
\colrule

\interiorquiver{4}{2}
&
$\begin{gathered}(2,4,3,2), (3,4,3,2),(3,5,4,2)\\(3,5,4,3), (3,6,4,2),(3,6,5,\textcolor{red}{4})\\(3,6,5,3), (\textcolor{red}{4},6,4,2),(4,7,5,3)\\(4,8,6,\textcolor{red}{4}),(4,8,6,3),(5,9,6,3)\\(5,10,7,4), (6,12,8,4)\end{gathered}$
&
\\
\colrule

\interiorquiver{5}{2}
&
$\begin{gathered}(3,5,4,3,2), (3,6,5,4,3)\\(3,6,5,4,2), (4,8,6,4,2)\end{gathered}$
&
\\
\colrule

\interiorquiver{5}{3}
&
$(2,4,6,4,2), (2,3,4,3,2)$
&
\\
\colrule

\interiorquiver{6}{2}
&
$(3,6,5,4,3,2)$
&
\\
\end{tabular}
\end{ruledtabular}
\end{table*}

Let $j$ be the decorated interior vertex and let $\ell_{\mathrm{L}}=j$ and
$\ell_{\mathrm{R}}=r+1-j$ be its distances to the two boundaries, with
$2\le\ell_{\mathrm{L}}\le\ell_{\mathrm{R}}$. By Eq.~\eqref{eq:one_loop_beta_app},
the successive drops in the labels are nondecreasing as we move outward
along either arm. Since the drops on an arm of length $\ell$
sum to $n_j$, the first is at most $\lfloor n_j\mathbin{/}\ell\rfloor$.
At $j$ the two initial drops must sum to at least $n_j-2$, so
\begin{equation}
 \lfloor n_j\mathbin{/}\ell_{\mathrm{L}}\rfloor+\lfloor n_j\mathbin{/}\ell_{\mathrm{R}}\rfloor\ge n_j-2.
 \label{eq:arm-bound}
\end{equation}

This bound explains the two infinite families in
Table~\ref{tab:quiver-classification}. For $\ell_{\mathrm{L}}=\ell_{\mathrm{R}}=2$, the
central label is unbounded and the three inequalities in the table
are the balance conditions at the three vertices. For $\ell_{\mathrm{R}}\ge3$,
Eq.~\eqref{eq:arm-bound} implies $n_j(1-1\mathbin{/}\ell_{\mathrm{L}}-1\mathbin{/}\ell_{\mathrm{R}})\le2$,
so $n_j\le12$. The right arm can therefore be arbitrarily long only
if $\lfloor n_j\mathbin{/}\ell_{\mathrm{L}}\rfloor\ge n_j-2$, which requires $\ell_{\mathrm{L}}=2$
and $n_j=4$. For $\ell_{\mathrm{R}}\ge5$ the two neighbors must then have labels
$2$ and $4$. The right arm can contain arbitrarily many consecutive
$4$'s, but after the first decrease the only possible nonempty tails
are $(2)$, $(3)$, and $(3,2)$.

The remaining cases form a finite set. For $\ell_{\mathrm{L}}=2$, we need only
check $\ell_{\mathrm{R}}=3,4$ when $n_j=4$, while Eq.~\eqref{eq:arm-bound} gives
$\ell_{\mathrm{R}}\le6$ when $n_j\ge5$. For $\ell_{\mathrm{L}}\ge3$ the same bound gives
$n_j\le6$ and $\ell_{\mathrm{R}}\le4$.
Enumerating the nondecreasing integer drops within these bounds gives
the remaining interior configurations in the table.

At fixed labels, adding a second antisymmetric hypermultiplet at $s$
reduces $w_s$ by $n_s-2$ without affecting the other vertices.
Thus $s$ is admissible precisely when $n_s\ge4$ and $w_s\ge n_s-2$
before the addition. For the interior configurations the table marks
these vertices in red, except in the three-vertex family where the
criterion applies directly to $(n_1,n_2,n_3)$.

\end{document}